\documentclass[pdflatex,sn-mathphys-num]{sn-jnl}
\usepackage{nicematrix}
\usepackage{graphicx}%
\usepackage{multirow}%
\usepackage{upgreek}
\usepackage{amsmath,amssymb,amsfonts}%
\usepackage{amsthm}%
\usepackage{braket}
\usepackage{mathrsfs}%
 \usepackage[normalem]{ulem}
\usepackage{subcaption}
\usepackage[title]{appendix}%
\usepackage{xcolor}%
\usepackage{textcomp}%
\usepackage{manyfoot}%
\usepackage{booktabs}%
\usepackage{algorithm}%
\usepackage{algorithmicx}%
\usepackage{algpseudocode}%
\usepackage{tabularray}
\UseTblrLibrary{siunitx}
\usepackage{listings}%

\usepackage{subcaption} 
\usepackage{tikz} 
\usepackage{amsmath,amsfonts,amsthm, mathtools}
\usepackage{float}
\usepackage{dsfont}
\usepackage{csquotes}
\usepackage{amssymb}
\usepackage{verbatim}
\usepackage{mathtools}
\usepackage{rotating}
\usepackage{thmtools, thm-restate}
\usepackage{bm}
\usepackage{mathtools}
\definecolor{darkred}  {rgb}{0.5,0,0}
\definecolor{darkblue} {rgb}{0,0,0.5}
\definecolor{darkgreen}{rgb}{0,0.5,0}
\hypersetup{
  colorlinks = true,
  urlcolor  = blue,         
  linkcolor = darkblue,     
  citecolor = darkgreen,    
  filecolor = darkred       
}
\theoremstyle{definition}

\newtheorem{protocol}{Protocol}

\newcommand{\mbb}{\mathbb}
\newcommand{\mc}{\mathcal}

\newcommand{\tr}{\textrm{Tr}}

\usepackage{multirow}
\newcommand{\op}[2]{|#1\rangle\langle#2|}

\definecolor{cool_green}{rgb}{0.0, 0.5, 0.0}

\newcommand{\blk}{\color{black}}

\usepackage{blkarray}
\usepackage{adjustbox}
\usepackage{graphicx}
\usepackage{bm}
\usepackage{bbm}
\begin{document}
\title[An ancilla-assisted framework for frequency-encoded quantum information processing]{An ancilla-assisted framework for frequency-encoded quantum information processing}
\author*[1]{\fnm{St\'ephane} \sur{Vinet}} \email{svinet@uwaterloo.ca} 

\author*[1,2]{\fnm{Yujie} \sur{Zhang}}\email{yujie4physics@gmail.com}

\author[1,3]{\fnm{Thomas} \sur{Jennewein}}\email{thomas.jennewein@uwaterloo.ca}

\affil[1]{\orgdiv{Institute for Quantum Computing and Department of Physics \& Astronomy}, \orgname{University of Waterloo}, \orgaddress{\street{200 University Ave W}, \city{Waterloo}, \postcode{N2L 3G1}, \state{Ontario}, \country{Canada}}}
\affil[2]{\orgdiv{Perimeter Institute for Theoretical Physics}, \orgaddress{\street{31 Caroline Street North}, \city{Waterloo}, \postcode{N2L 2Y5}, \state{Ontario}, \country{Canada} }}

\affil[3]{\orgdiv{Department of Physics}, \orgname{Simon Fraser University}, \orgaddress{\street{8888 University Dr W}, \city{ Burnaby}, \postcode{V5A 1S6}, \state{British Columbia}, \country{Canada}}}
\presentaddress{St\'ephane Vinet: Quantum Labs, Cisco Systems, 3232 Nebraska Ave, Santa Monica, California, 90404, USA}


\abstract{
Frequency-encoded photonic systems offer a natural route to high-dimensional quantum information processing, but measurements of coherence between frequency bins often require fast modulation or time-resolved detection, together with a stable timing reference to avoid effective dephasing in the frequency-bin basis. In this work, we develop an ancilla-assisted framework for dephasing-free frequency measurements, in which the measurement is programmed by a reference optical field that shares the signal’s phase evolution and is implemented using linear optics and time- and frequency-non-resolving detectors. We derive the effective measurements induced by single-photon and coherent-state ancillas and apply the resulting protocols to quantum state tomography, state-overlap estimation, and entanglement and Schmidt-number certification. Finally, we discuss free-space implementations using co-transmitted ancillas, which can reduce sensitivity to spatial-mode distortions by exploiting the correlated spatial transformations experienced by the signal and reference.
}


\maketitle

\section{Introduction}

Photonic platforms play an important role in quantum communication and quantum networking, where quantum states must be transmitted, processed, and measured reliably \cite{nielsen2010quantum,Gisin2007,Kimble2008,Awschalom2021}. Frequency-bin encoding has recently emerged as a promising approach, supporting multiple orthogonal modes within a single optical channel, on-chip generation, and multiplexed transmission \cite{kues2017chip,zhang2023chip,xie2015}.  While state preparation has advanced significantly, the implementation of general measurements remains experimentally demanding.


Existing frequency-bin measurement schemes employ electro-optic modulation \cite{Lukens2017,Lu2020,Lu:23} or exploit time-resolved detection \cite{cui2020,Vinet2025,vinet_time-resolved_2026}. Both approaches impose demanding timing requirements. Time-domain interference requires detectors with sufficient temporal resolution to resolve the beat frequencies between the relevant frequency bins, whereas electro-optic schemes require that the phase of the receiver-side modulation remain stable relative to the reference defining the transmitted frequency-bin state. Insufficient detector resolution in the former case, or an uncontrolled timing reference in either case, can suppress sensitivity to frequency-basis coherence. While electro-optic frequency-bin processors 
typically manipulate modes separated by tens of GHz, owing to practical modulation-bandwidth constraints, photonic qubit encoding based on $\chi^{(2)}$ and $\chi^{(3)}$ nonlinearities can support spectral modes separated by hundreds of gigahertz to the terahertz scale~\cite{steiner2021ultrabright,pang2025versatile}. Such frequency separations place stringent demands on timing stability. For instance, even at a relatively modest separation of $25~\mathrm{GHz}$, corresponding to a standard ITU-T dense wavelength-division multiplexing (DWDM) channel spacing, a timing fluctuation of only $5~\mathrm{ps}$ produces a phase shift of approximately $0.79~\mathrm{rad}$. Recent frequency-bin experiments maintain this phase coherence by driving the electro-optic modulators from a common oscillator~\cite{tagliavacche_frequency-bin_2025,KhodadadKashi_2025}. For spatially separated nodes, the same principle can be implemented by distributing the radio-frequency (RF) reference over an optical fiber. However, extending such phase-referenced measurements to moving free-space links is considerably more demanding, as the propagation delay varies continuously and the corresponding phase reference must be maintained throughout the link.

These limitations motivate measurements in which the signal is compared with an ancillary optical field that shares its phase evolution. A common timing uncertainty can dephase each field individually, but joint coherences within subspaces of fixed total frequency remain unaffected by this common-mode phase evolution.
Joint measurements can exploit these preserved coherences to probe the signal relative to the ancilla, without an independently stabilized timing reference. This mechanism is closely related to quantum reference frames and dephasing-free subspaces \cite{Bartlett2007,Lidar1998,Kwiat2000}. Relative timing and mode matching between the interfering fields must still be controlled.

Hong--Ou--Mandel (HOM) interference realizes such an optical comparison by measuring the overlap between two single-photon states \cite{HOM1987}, and related two-photon interference techniques have been explored for precision timing and clock synchronization \cite{Giovannetti2001,Bahder2004,Quan2016}.  Programmable measurements using multiple identical reference photons have also been established \cite{Chabaud2018}. Tsujimoto \textit{et al.} demonstrated HOM-based tomography of polarization qubits using quantum and classical probes, and proposed its application to frequency qudits \cite{Tsujimoto2023}. These developments motivate a systematic treatment of the role of the optical reference in frequency-encoded measurements.


Here, we develop a general ancilla-assisted framework for dephasing-free frequency measurements. We derive the effective measurements induced by single-photon and coherent-state ancillas using only linear optics and time- and frequency-non-resolving detectors. We apply these protocols to high-dimensional entanglement certification and discuss how a bank of co-transmitted ancillas enables the receiver to select the measurement without requiring a locally synchronized optical reference. We further examine realistic free-space implementations, and study the relative-delay, spatial-overlap, and loss requirements needed to realize the ancilla-assisted protocol.  

\section{Methods: theoretical framework and assumptions}
\label{sec:preliminaries}
In this paper, we work in the Heisenberg picture, in which prepared states are time independent and measurement operators carry the explicit time dependence. We distinguish signal and ancilla ports $S$ and $A$, each supporting $n$ orthonormal frequency modes with equally spaced frequencies $\{\omega_k\}_{k=1}^n$. Their spacing is $\delta\omega=\omega_{k+1}-\omega_k$ in angular-frequency units. We denote the frequency-bin spacing in hertz by $\Delta f=\delta\omega/(2\pi)$. In the ideal discrete-frequency description, a pure single-photon signal has the form

\begin{equation}\label{eq:signal_state}
\ket{\psi}^{S}=\hat a_{S,\psi}^{\dagger}\ket{0}
=\sum_{k=1}^{n}\psi^k\ket{\omega_k}^{S},
\qquad
\sum_k|\psi^k|^2=1,
\end{equation}
where $\hat a_{S,\psi}^{\dagger}\coloneqq\sum_k\psi^k\hat a_{S,k}^{\dagger}$. A signal state is described by a density operator $\rho^S$ on $\mathcal H_n^S\coloneqq\mathrm{span}\{\ket{\omega_k}^S\}_{k=1}^n$. Single-photon ancillas are defined analogously; coherent-state ancillas are introduced in Sec.~\ref{sec:coherent}.

\begin{figure}[t]
\centering
\includegraphics[width=\textwidth]{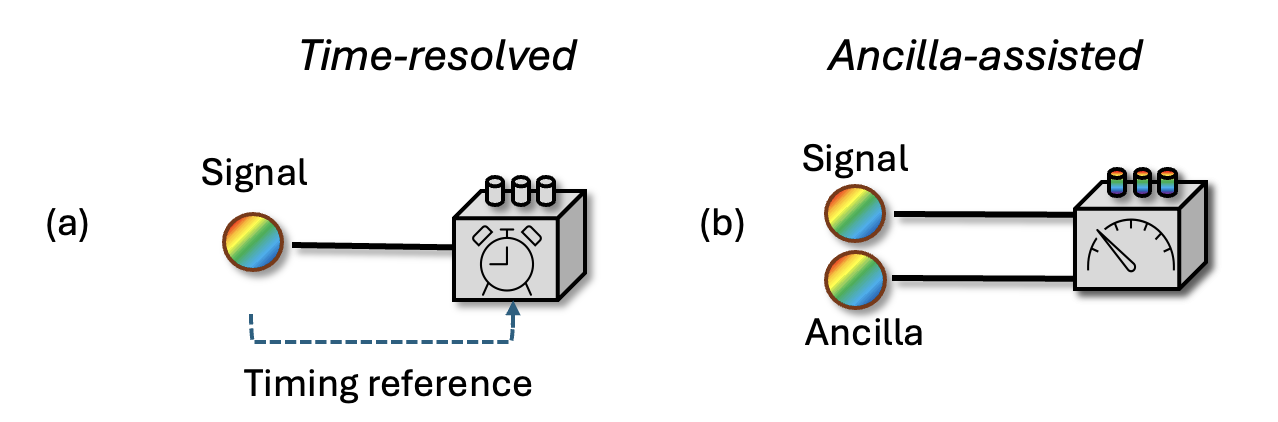}
\caption{Frequency-bin measurements. (a) A time-sensitive device accessing
inter-bin interference relative to a timing reference. (b) An ancillary optical reference allows the signal to be measured with time- and frequency-non-resolving detection.}
\label{fig:Time-resolved}
\end{figure}

\subsection{Projective measurements and effective dephasing}

Consider an ideal projective measurement with projectors
\begin{align}
\mathbb P_m^S(t)=\op{v_m(t)}{v_m(t)}^S\qquad \text{with }\ket{v_m(t)}^S=\sum_{k=1}^{n}v_m^k e^{i\omega_k t}\ket{\omega_k}^S,
\label{eq:proj} 
\end{align}
The corresponding annihilation operator is $\hat a_{S,v_m}(t)=\sum_k(v_m^k)^*e^{-i\omega_k t}\hat a_{S,k}$, so that $\hat a_{S,v_m}^{\dagger}(t)\ket{0}=\ket{v_m(t)}^S$.

Such measurements can be implemented using electro-optic modulators (EOMs), as discussed in~\cite{Lukens2017}, or via passive linear optics combined with time-resolved detection, as proposed in~\cite{cui2020}. In practice, however, realizing these measurements depends on strong experimental idealizations. For instance, the scheme in~\cite{cui2020} requires large, complex interferometers and, crucially, near-perfect time-resolved detection. Likewise, EOM-based implementations require a stable phase reference between the sender and receiver and typically operate only on a single spatial mode. \blk 

A realistic time-resolved detector does not implement an instantaneous projection at a sharply defined time $t$. Instead, finite timing resolution averages these measurement operators over the unresolved detection time. For a uniform timing uncertainty distribution with half-width $T_d$, the effective measurement is\footnote{The response time $T_d$ is assumed to be much shorter than the temporal width of the optical pulse, as is typical in frequency-encoded systems.}
\begin{align}
&\bar{\mathbb{P}}_m^{S}(t)
:= \frac{1}{2T_d}\int_{t-T_d}^{t+T_d} \mathbb{P}_m^{S}(\tau)d\tau \notag \\
&= \sum_{k,k'=1}^{n} v^{k}_{m}(v^{k'}_{m})^*
e^{i(k-{k'})\delta\omega t} 
\text{sinc} \big(T_d\delta\omega(k-{k'})\big) 
\op{\omega_k}{\omega_{k'}}^{S} \label{eq:time-avg}
\end{align}
where $\text{sinc}(x)\coloneqq \sin(x)/x$. 

The suppression of each off-diagonal term depends on the frequency separation $|k-k'|\delta\omega$ and
the timing uncertainty width $T_d$.

The sufficient condition $T_d(n-1)\delta\omega\ll1$ preserves all coherences across the encoded bandwidth, giving $\bar{\mathbb P}_m^S(t)\simeq\mathbb P_m^S(t)$. Conversely, for $T_d\delta\omega\gg1$, the measurement approaches its frequency-diagonal form,
\begin{equation}
\Delta(\mathbb P_m^S)
=\sum_{k=1}^{n}|v_m^k|^2\op{\omega_k}{\omega_k}^S,
\label{eq:dephased}
\end{equation}
and loses sensitivity to frequency-basis coherence \cite{Chitambar2016,liu2017,Theurer2019}. For example, for a frequency-bin spacing $\Delta f=10~\mathrm{GHz}$, the beat period is $100~\mathrm{ps}$, whereas $1/\delta\omega\simeq16~\mathrm{ps}$. Importantly, a known timing offset only rotates the measurement basis; it is averaging over an unknown offset that causes dephasing.



\subsection{Joint measurements and global dephasing}
\label{subsec:joint_dephasing}

In the absence of ultra-fast timing resources (fully dephased limit), signal-only projective measurements cannot probe off-diagonal coherence. We now show an optical ancilla can
retain the required relational information even when an external timing reference is
unavailable.

In quantum theory, a generalized measurement is described by a positive-operator-valued measure (POVM) $\{\mbb{E}_m^{S}\}_m$, where each POVM element $\mbb{E}_m^{S}$ is positive semidefinite and $\sum_m \mbb{E}_m^{S}=\mbb{I}^S_{n}$. By Naimark's dilation theorem~\cite{Oszmaniec2017}, any POVM on the system can be realized by performing a projective measurement on an extended system--ancilla space. 
Concretely, given an ancilla state $\rho^{A}$ on $\mathcal H_n^{A}$ and a joint projective measurement $\{\mathbb{P}_m^{SA}\}_m$ on $\mathcal H_n^{S}\otimes\mathcal H_n^{A}$, the resulting POVM elements acting on the signal are
\begin{equation}
\mbb{E}_m^{S}(t)=\tr_{A} \left[(\mathbb{I}^{S}\otimes\rho^{A}) \mathbb{P}_m^{SA}(t)\right].
\label{eq:povm_dilation}
\end{equation}

In the Heisenberg picture, the joint projectors also carry the time dependence. For concreteness, consider a rank-one projector
\begin{align}
\mathbb{P}_m^{SA}(t) &= \op{v_m(t)}{v_m(t)}^{SA}, \notag\\
\ket{v_m(t)}^{SA} &= \sum_{j,k=1}^{n} v^{jk}_{m}  e^{i(\omega_k+\omega_j)t}\ket{\omega_k}^{S}\ket{\omega_j}^{A},
\label{eq:proj-joint}
\end{align}
with $\sum_{j,k}|v^{jk}_{m}|^2=1$.
Writing $\Pi_\Omega^{SA}$ for the projector onto the sector with total angular frequency $\Omega$, the resulting global dephasing map is
\begin{equation}
\Delta_{\mathrm{glob}}(\mathbb P_m^{SA})
=\sum_\Omega\Pi_\Omega^{SA}\mathbb P_m^{SA}(0)\Pi_\Omega^{SA}.
\label{eq:global_dephasing_def}
\end{equation}

Unlike independent dephasing $\Delta^S\otimes\Delta^A$, global dephasing preserves coherences within degenerate total-frequency subspaces. For example, $\ket{\omega_j}^S\ket{\omega_k}^A$ and $\ket{\omega_k}^S\ket{\omega_j}^A$ acquire the same phase under a common time shift, so their relative coherence survives. Such subspaces are dephasing-free \cite{Lidar1998,Kwiat2000}; this exchange degeneracy requires matching spectra but not equally spaced bins.

The induced measurement after global dephasing is therefore
\begin{equation}
\mathbb E_m^S
=\tr_A \left[(\mathbb I^S\otimes\rho^A)
\Delta_{\mathrm{glob}}(\mathbb P_m^{SA})\right].
\label{eq:effective}
\end{equation}

Suitable joint measurements and ancilla preparations can yield POVM elements that are non-diagonal in the signal's frequency basis. The following protocols exploit this possibility using linear optics and time-non-resolving detectors.

\section{Results: ancilla-programmed measurements}
\label{sec:ancilla_experiment}

We now construct measurements whose settings are programmed by an ancillary optical field, while the receiver uses fixed linear optics and time- and frequency-non-resolving detectors. Throughout this section, the signal contains exactly one photon, the unencoded optical modes are matched, and detection is ideal. 
\subsection{Single-photon--ancilla-assisted scheme}
\label{subsec:one_photon_ancilla}

As a simple illustrative example,  we first consider an independently prepared single-photon ancilla on the same frequency modes as the signal. Interfering the two photons at a balanced beam splitter implements an optical comparison whose outcome depends on their spectral overlap.

\begin{figure}[t]
    \centering
    \includegraphics[width=0.8\textwidth]{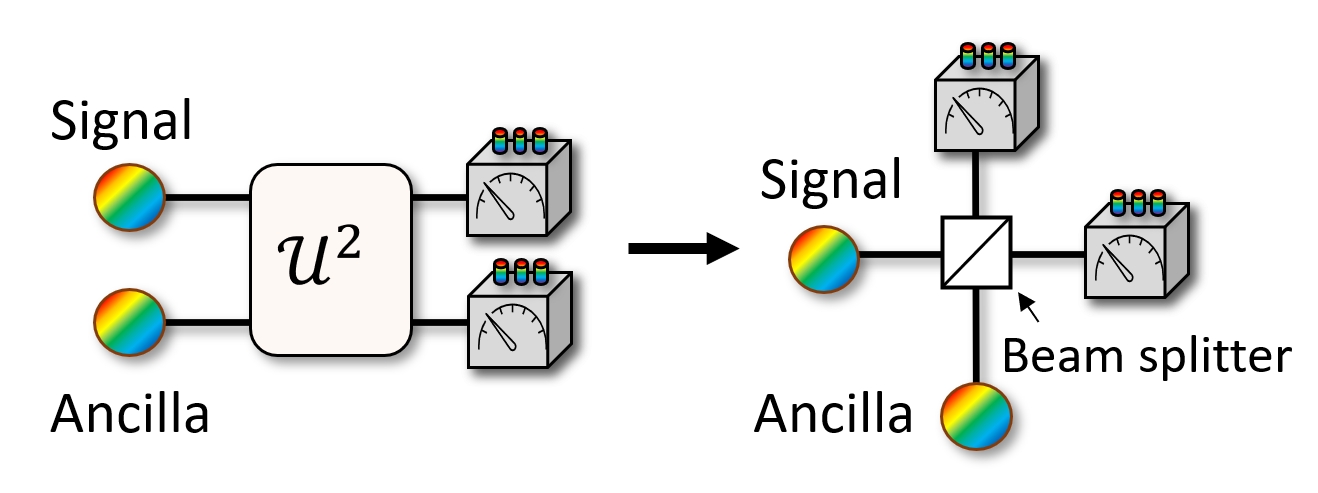}
    \caption{Linear-optical implementation: the signal and a single-photon ancilla interfere at a balanced beam splitter, the simplest unitary we consider here. With one photon per input and ideal photon detectors at each output, a coincidence detection projects their internal states onto the antisymmetric subspace. Preparing the ancilla in $\ket\phi$ yields the signal POVM element $(\mathbb I-\op\phi\phi)/2$, proportional to the projector onto the subspace orthogonal to $\ket\phi$. 
    }
    \label{fig:Lo-implement}
\end{figure}

\begin{protocol}[Single-photon ancilla]
\label{result:one-ancilla-n}
The ancilla is prepared in $\rho^A=\op{\phi}{\phi}^A$, where
$\ket{\phi}^A=\sum_{k=1}^{n}\phi^k\ket{\omega_k}^A$
is defined analogously to the signal state in Eq.~\ref{eq:signal_state},
with $\sum_{k=1}^{n}|\phi^k|^2=1$. The ancilla and the signal are interfered at a balanced beam splitter as shown in Fig.~\ref{fig:Lo-implement}. 
A coincidence between the two output detectors corresponds to the following POVM element acting on the signal:
\begin{equation}
\mathbb E^S(\phi)
=\frac{1}{2}\left(\mathbb I^S-\op{\phi}{\phi}^S\right).
\label{eq:proto1}
\end{equation}
Together with the complementary POVM element $\mathbb I^S-\mathbb E^S(\phi)$, this defines a complete binary POVM.
\end{protocol}

\textit{Derivation and implementation.} 
A coincidence count corresponds to the projector onto the antisymmetric subspace,
\begin{align}
&\mathbb{P}^{SA}=\sum_{j<k}\op{\Psi^-_{jk}}{\Psi^-_{jk}}^{SA}=\frac{1}{2}\bigl(\mathbb{I}^{SA}-\mathrm{SWAP}\bigr),
\label{eq:antisym_swap}
\end{align}
where $\ket{\Psi^-_{jk}}^{SA}\coloneqq \frac{1}{\sqrt2}\Bigl(\ket{\omega_j}^{S}\ket{\omega_k}^{A}-\ket{\omega_k}^{S}\ket{\omega_j}^{A}\Bigr)$, and $\mathrm{SWAP}\ket{\omega_k}^{S}\ket{\omega_j}^{A}=\ket{\omega_j}^{S}\ket{\omega_k}^{A}$ is the swap operator. 
The antisymmetric projector $\mathbb{P}^{SA}$ project onto states $\ket{\Psi^-_{jk}}^{SA}$ that has a definite total frequency, so $\Delta_{\mathrm{glob}}(\mathbb{P}^{SA})=\mathbb{P}^{SA}$, it follows that
\begin{align}
&\mbb{E}^{S}(\phi)
=\tr_A \left[(\mathbb{I}^{S}\otimes\op{\phi}{\phi}^{A})\Delta_{\mathrm{glob}}(\mathbb{P}^{SA})\right]=\frac{1}{2}\Bigl(\mathbb{I}^{S}-\op{\phi}{\phi}^{S}\Bigr),
\end{align}
which establishes Eq.~\eqref{eq:proto1}.

Equation~\eqref{eq:proto1} therefore shows that, for any chosen $\ket{\phi}^{S}$, the scheme implements an exclusion effect proportional to $\mathbb I^S-\op{\phi}{\phi}^S$. For an arbitrary pure signal state $\ket{\psi}^S$, the corresponding coincidence probability is
\begin{equation}
P_{\mathrm{coin}}(\psi,\phi)
=\frac{1}{2}\left(1-|\braket{\phi|\psi}|^2\right).
\label{eq:single_ancilla_probability}
\end{equation}
In particular, this probability vanishes for $\ket{\psi}=\ket{\phi}$ and reaches $1/2$ for orthogonal states.

We implement the joint projector $\mathbb P^{SA}$ using passive linear optics and \textit{time- and frequency-non-resolving} detectors. A linear-optical unitary $U$ maps input ports $S,A$ to output ports $C,D$. Assuming one photon per input,  the output detection projector $\mathbb P^{CD}$ is pulled back to
\begin{equation}
\mathbb P^{SA}=U^\dagger\mathbb P^{CD}U.
\label{eq:pullback_general}
\end{equation}

For Protocol~\ref{result:one-ancilla-n}, a $50{:}50$ beam splitter $U_{\mathrm{BS}}$ transforms the frequency-mode creation operators as
\begin{align}
U_{\mathrm{BS}}\hat a_{S,k}^\dagger U_{\mathrm{BS}}^\dagger 
=\frac{\hat a_{C,k}^\dagger+\hat a_{D,k}^\dagger}{\sqrt2},\qquad U_{\mathrm{BS}} \hat a_{A,k}^\dagger U_{\mathrm{BS}}^\dagger
&=\frac{\hat a_{C,k}^\dagger-\hat a_{D,k}^\dagger}{\sqrt2},
\label{eq:BS_forward}
\end{align}

With one photon per input, a coincidence (one click at each output) corresponds to
\begin{equation}
\mathbb P^{CD}=\sum_{j,k=1}^{n}\op{\omega_j}{\omega_j}^{C}\otimes\op{\omega_k}{\omega_k}^{D}.
\label{eq:P_CD}
\end{equation}
Restricted to this input subspace, its pullback is the antisymmetric projector (Appendix~\ref{app:pullback}),
\begin{equation}
\mathbb P^{SA}=U_{\mathrm{BS}}^\dagger\mathbb P^{CD}U_{\mathrm{BS}}
=\sum_{j<k}\op{\Psi^-_{jk}}{\Psi^-_{jk}}^{SA},
\label{eq:pullback_BS}
\end{equation}
as required in Protocol~\ref{result:one-ancilla-n}.

\par\textit{Extension to multiple identical ancillas.}
The protocol extends to $m$ identical single-photon ancillas through the programmable comparison measurement of Chabaud \textit{et al.}~\cite{Chabaud2018}. Let $A=A_1\cdots A_m$, with $\rho^A=\bigotimes_{j=1}^m\op{\phi}{\phi}^{A_j}$, and let $\mathbb P_{\mathrm{sym}}^{SA}$ project onto the symmetric subspace of the $m+1$ frequency registers. On inputs $\rho^S\otimes\rho^A$, their linear-optical implementation reproduces the binary statistics of $\{\mathbb P_{\mathrm{sym}}^{SA},\mathbb I^{SA}-\mathbb P_{\mathrm{sym}}^{SA}\}$.

The symmetric outcome induces the signal POVM element
\begin{equation}
\tr_A\!\left[(\mathbb I^S\otimes\rho^A)\mathbb P_{\mathrm{sym}}^{SA}\right]
=\frac{\mathbb I^S+m\op{\phi}{\phi}^S}{m+1}.
\label{eq:multi_sym_reduction}
\end{equation}
The complementary outcome therefore induces
\begin{equation}
\mathbb E_m^S(\phi)=\frac{m}{m+1}\left(\mathbb I^S-\op{\phi}{\phi}^S\right).
\label{eq:multi_copy}
\end{equation}
For $m=1$, this recovers Protocol~\ref{result:one-ancilla-n}. As $m$ increases, the binary POVM approaches $\{\mathbb I^S-\op{\phi}{\phi}^S,\op{\phi}{\phi}^S\}$, with each outcome probability differing from its ideal value by at most $1/(m+1)$.

This extension remains compatible with the global dephasing encountered in time-non-resolved frequency-bin processing. Since every term in $P_{\mathrm{sym}}^{SA}$ is a projection onto the subspace with the same total frequency, it thus commutes with the joint time evolution and is invariant under global dephasing. Therefore, $P_{\mathrm{sym}}^{SA}$ is unchanged by a
common timing uncertainty, yielding the same signal
POVM element in Eq.~\eqref{eq:multi_copy}, i.e., $\Delta_{\mathrm{glob}}(\mathbb P_{\mathrm{sym}}^{SA})
=\mathbb P_{\mathrm{sym}}^{SA}.$

\par The ancilla in Protocol~\ref{result:one-ancilla-n} can be generated locally when a stable spectral-phase relation with the signal is available. Alternatively, the sender can transmit a finite bank of generally distinct ancilla states $\{\ket{\phi_i}\}_{i=1}^{N_A}$ alongside the signal in separate optical modes. The receiver chooses the measurement setting by selecting which ancilla to interfere with the signal at the fixed beam splitter; unused ancillas are discarded.

When the signal and selected ancilla share the same phase evolution, the transmitted reference makes the measurement insensitive to common timing uncertainty while retaining receiver-side measurement choice. This removes the need for an independently synchronized receiver reference, but relative delays, optical-path phases, and unencoded mode matching must still be controlled. 
The time-multiplexed implementation and its channel requirements, including the effects of finite photon bandwidth and residual temporal mismatch on two-photon interference, are discussed in Sec.~\ref{sec:turbulence}.

\subsection{Coherent-state-ancilla-assisted schemes}
\label{sec:coherent}
For a more practical application of our method, we next consider using a coherent state as the ancilla, prepared in a chosen spectral mode, with the same balanced beam splitter unitary, as has been studied for HOM-based tomography~\cite{Tsujimoto2023}.  While the signal remains a single photon, the coherent reference introduces a Poisson distribution of ancilla photon numbers. 

Coherent states can be generated deterministically with a well-controlled mean photon number, making them a practical resource for ancilla-assisted programmable quantum measurements~\cite{Kumar2021}. We consider the same linear-optical setup as in the single-photon-ancilla scheme: the signal port contains a single frequency-encoded photon, while the ancilla occupies a chosen spectral mode. The ancilla state is
\begin{equation}
\ket{\alpha_\phi}^A
=e^{-\mu/2}\sum_{m=0}^{\infty}
\frac{\alpha^m}{\sqrt{m!}}\ket{m_\phi}^A,
\qquad
\mu=|\alpha|^2>0,
\label{eq:coh_poisson}
\end{equation}
where $\ket{m_\phi}^A=(\hat a_{A,\phi}^{\dagger})^m\ket{0}/\sqrt{m!}$ and $\hat a_{A,\phi}^{\dagger}=\sum_k\phi^k\hat a_{A,k}^{\dagger}$, with $\sum_k|\phi^k|^2=1$.
The overall phase of $\alpha$ does not affect the photon-count statistics, whereas the amplitudes and phases of the coefficients $\phi^k$ specify the programmed measurement.

\begin{protocol}[Coherent ancilla with number-resolving detectors]
\label{result:coh-NR}
Prepare the ancilla in $\ket{\alpha_\phi}^A$ with mean photon number $\mu$, and using photon-number-resolving detectors at the two output ports of the setup in Protocol~\ref{result:one-ancilla-n}, record the outcome $(r,s)$, where $r$ and $s$ are the detected photon numbers. This outcome induces a POVM element $\mbb E^S_{r,s}(\phi,\mu)$ on the signal. For example, $(r,s)=(1,1)$ yields
\begin{equation}
\mbb E^S_{1,1}(\phi,\mu)
=\frac{\mu e^{-\mu}}{2}
\Bigl(\mathbb I^S-\op{\phi}{\phi}^S\Bigr).
\label{eq:proto2}
\end{equation}
\end{protocol}

\begin{protocol}[Coherent ancilla with click detectors]
\label{result:coh-click}
With the ancilla in $\ket{\alpha_\phi}^A$ with mean photon number $\mu$, and threshold detectors (click/no-click) at the same outputs, the event in which both detectors click induces the binary POVM
$\{\mbb E^S_{\mathrm{click}}(\phi,\mu),\mathbb I^S-\mbb E^S_{\mathrm{click}}(\phi,\mu)\}$,
where
\begin{equation}
\mbb E^S_{\mathrm{click}}(\phi,\mu)
=\Bigl(1-e^{-\mu/2}\Bigr)
\left[\mathbb I^S-\frac{\mu}{2(e^{\mu/2}-1)}
\op{\phi}{\phi}^S\right].
\end{equation}
\end{protocol}

\textit{Derivation of the effective POVM elements in Protocols~\ref{result:coh-NR} and~\ref{result:coh-click}.}
Photon-number conservation implies that different ancilla number sectors do not interfere in the output count statistics. Thus, the expansion in Eq.~\eqref{eq:coh_poisson} contributes with Poisson weights
\begin{equation}
P_m=e^{-\mu}\frac{\mu^m}{m!}.
\end{equation}

The fields in ports $S$ and $A$ interfere at a $50{:}50$ beam splitter $U_{\mathrm{BS}}$, followed by time- and frequency-non-resolving detection at output ports $C,D$. Let $\mathbb P^{CD}_{r,s}$ denote the output projector for detecting $r$ photons in $C$ and $s$ photons in $D$:
\begin{equation}
\mathbb P^{CD}_{r,s}
=\sum_{\substack{\vec n\in\mathbb N_0^n\\ \sum_k n_k=r}}
\sum_{\substack{\vec m\in\mathbb N_0^n\\ \sum_k m_k=s}}
\op{\vec n}{\vec n}^C\otimes\op{\vec m}{\vec m}^D,
\end{equation}
where $\ket{\vec n}^C=\prod_{k=1}^n(\hat a_{C,k}^\dagger)^{n_k}\ket{0}/\sqrt{\prod_k n_k!}$, and $\ket{\vec m}^D$ is defined analogously. The resulting POVM element acting on the signal
single-photon space is
\begin{equation}
\mbb E^S_{r,s}(\phi,\mu)
=\tr_A\!\left[
(\mathbb I^S\otimes\op{\alpha_\phi}{\alpha_\phi}^A)
U_{\mathrm{BS}}^\dagger\mathbb P^{CD}_{r,s}U_{\mathrm{BS}}
\right].
\label{eq:Pi_rs_def}
\end{equation}
The beam splitter preserves total frequency, and the output count projectors are diagonal in the occupation-number basis. The corresponding joint measurement operators are therefore invariant under global dephasing.

A direct calculation (Appendix~\ref{app:Pi_rs}) yields, for $r+s\geq1$,
\begin{align}
\mbb E^S_{r,s}(\phi,\mu)
&=\frac{e^{-\mu}\mu^{r+s-1}}{(r+s-1)!}
\frac{\binom{r+s}{s}}{2^{r+s}}\times\left[
\mathbb I^S+
\left(\frac{(r-s)^2}{r+s}-1\right)
\op{\phi}{\phi}^S
\right].
\label{eq:Pi_rs_closed}
\end{align}
The remaining POVM element is $\mbb E_{0,0}^S=0$, and
the elements satisfy $\sum_{r,s}\mbb E_{r,s}^S=I^S$.

For $(r,s)=(1,1)$, this gives
\begin{equation}
\mbb E^S_{1,1}(\phi,\mu)
=\frac{\mu e^{-\mu}}{2}
\Bigl(\mathbb I^S-\op{\phi}{\phi}^S\Bigr),
\end{equation}
as stated in Protocol~\ref{result:coh-NR}. The prefactor is maximized at $\mu=1$, where $\max_\mu\mu e^{-\mu}/2=1/(2e)\approx0.184$.

If instead we coarse-grain over all equal nonzero splits, we obtain
\begin{align}
\mbb E^S_{\mathrm{split}}(\phi,\mu):=\sum_{r=1}^{\infty}\mbb E^S_{r,r}(\phi,\mu)=e^{-\mu}I_1(\mu)
\Bigl(\mathbb I^S-\op{\phi}{\phi}^S\Bigr),
\end{align}
where $I_1$ is the modified Bessel function of the first kind. The prefactor $e^{-\mu}I_1(\mu)$ is maximized at $\mu\approx1.545$, where it attains approximately $0.219$.

For threshold detectors, the coincidence event corresponds to coarse-graining over outcomes with $r,s\geq1$, yielding
\begin{align}
\mbb E^S_{\mathrm{click}}(\phi,\mu)
:=\sum_{r\geq1,\,s\geq1}\mbb E^S_{r,s}(\phi,\mu)=\Bigl(1-e^{-\mu/2}\Bigr)
\left[\mathbb I^S-\frac{\mu}{2(e^{\mu/2}-1)}
\op{\phi}{\phi}^S\right],
\label{eq:Pi_click}
\end{align}
as stated in Protocol~\ref{result:coh-click}.
As $\mu\to0$,
\begin{equation}
\mbb E^S_{\mathrm{click}}(\phi,\mu)
=\frac{\mu}{2}\Bigl(\mathbb I^S-\op{\phi}{\phi}^S\Bigr)
+O(\mu^2).
\end{equation}

The double-click POVM element thus becomes approximately proportional to the complementary projector, while its associated probability vanishes. 
\section{Applications}
\label{sec:applications}
\label{sec:entanglement-certification}

The ancilla-assisted measurements enable state characterization and entanglement certification from measured event probabilities. This section assumes one signal photon at each measured site, ideal detection, and matched unencoded modes. Loss and mode mismatch require the modified calibration discussed in Sec.~\ref{sec:turbulence}.

\textit{Quantum state tomography.}
An immediate application is state tomography~\cite{Tsujimoto2023}. 
For a measurement outcome described by the POVM element $\mbb E^S(\phi)=aI^S-b\ket{\phi}\bra{\phi}^S$, with $b>0$, the corresponding probability $p(\phi)$ determines
\begin{equation}
\tr \left[\rho^S\op{\phi}{\phi}^S\right]
=\frac{a-p(\phi)}{b}.
\label{eq:projector-from-coin}
\end{equation}
Protocol~\ref{result:one-ancilla-n} gives $a=b=1/2$, while Protocol~\ref{result:coh-click} gives $a=1-e^{-\mu/2}$ and $b=\mu e^{-\mu/2}/2$. Varying $\ket{\phi}$ over an informationally complete set therefore determines $\rho^S$ from the binary statistics, without the need for postselection.

\textit{State overlap and purity.}
The same beam-splitter setup measures the overlap of two unknown single-photon states~\cite{Hendrych2003, GarciaEscartin2013}. Prepare independent inputs with frequency states $\rho$ and $\sigma$, with all other degrees of freedom matched. Let $p_{\mathrm{coin}}$ denote the probability of detecting one photon in each output port. Their overlap is then
\begin{equation}
\tr(\rho\sigma)=1-2p_{\mathrm{coin}}.
\label{eq:state-overlap}
\end{equation}
For two independent copies, $\sigma=\rho$, the same measurement yields the purity $\tr(\rho^2)$ without tomography or a characterized reference state. A common timing offset leaves the measured overlap unchanged.

\textit{Certification of high-dimensional entanglement.}
More targeted information can be obtained without full tomography. For a bipartite signal $\rho^{S_1S_2}$, prepare characterized local ancillas at the two parties. Writing the local POVM elements as $\mbb E_i^{S_i}=a_iI^{S_i}-b_iP_i^{S_i}$, their joint probability 
$p_{12}=\tr \left[\rho^{S_1S_2}
\mathbb E_1^{S_1}\otimes\mathbb E_2^{S_2}\right]$ and its marginals probability $p_1, p_2$ then give
\begin{equation}
\tr\left[\rho^{S_1S_2}\mathbb P_1^{S_1}\otimes\mathbb P_2^{S_2}\right]
=\frac{a_1a_2-a_2p_1-a_1p_2+p_{12}}{b_1b_2}.
\label{eq:coherent-joint-projector}
\end{equation}

We use the fidelity with the maximally entangled state $\ket{\Phi_n}=n^{-1/2}\sum_{k=1}^n\ket{\omega_k}^{S_1}\ket{\omega_k}^{S_2}$ as a Schmidt-number witness; the signal need not equal this state. Choose the frequency basis $\ket{\phi_{0,j}}=\ket{\omega_j}$ and Fourier basis $\ket{\phi_{1,j}}=n^{-1/2}\sum_{k=1}^n e^{2\pi i(j-1)(k-1)/n}\ket{\omega_k}$, which are mutually unbiased in every dimension. For each $(b,j)$, prepare the local reference modes $\ket{\phi_{b,j}}$ and $\ket{\phi_{b,j}^*}$, with conjugation in the paired frequency basis. Denoting their projectors by $\mathbb P_{b,j}$ and $\widetilde{\mathbb P}_{b,j}$, define
\begin{equation}
C_b=\sum_{j=1}^n\tr\left[\rho^{S_1S_2}\mathbb P_{b,j}^{S_1}\otimes\widetilde{\mathbb P}_{b,j}^{S_2}\right].
\label{eq:Cb}
\end{equation}
These correlations bound the fidelity as $F_n:=\bra{\Phi_n}\rho^{S_1S_2}\ket{\Phi_n}\geq C_0+C_1-1$~\cite{ZhuHayashi2019}, and are widely used for higher-dimensional entanglement certification~\cite{Bavaresco2018}.

\begin{protocol}[Ancilla-assisted Schmidt-number certification]
\label{result:Schmidt-number-certification}
Evaluate $C_0,C_1$ using the $2n$ matched ancilla settings and Eq.~\eqref{eq:coherent-joint-projector}. Since any state of Schmidt number at most $r$ satisfies $F_n\leq r/n$~\cite{Terhal2000},
\begin{equation}
C_0+C_1>1+\frac rn
\quad\Longrightarrow\quad
\mathrm{SN}(\rho^{S_1S_2})\geq r+1,
\label{eq:Schmidt-number-condition}
\end{equation}
for $r=1,\ldots,n-1$. 
\end{protocol}
For example, the isotropic state $\rho_v=v\op{\Phi_n}{\Phi_n}+(1-v)\mathbb I/n^2$, with $0\leq v\leq1$, gives $C_0=C_1=v+(1-v)/n$. The witness certifies Schmidt number at least $r+1$ when $v>(n+r-2)/[2(n-1)]$.

\textit{Postselected qubit measurements and Bell correlations.}
In the two-bin case, Protocol~\ref{result:one-ancilla-n} also enables arbitrary projective measurements by postselection. For each setting $x$, choose uniformly between the orthogonal ancilla states $\ket{\phi_x}$ and $\ket{\phi_x^\perp}$ and perform the single-photon comparison. For a coincidence, assign the outcome $+$ when using $\ket{\phi_x^\perp}$ and $-$ when using $\ket{\phi_x}$, and group all other events into an inconclusive outcome $\varnothing$. The resulting effective POVM is
\begin{equation}
\left\{
\mbb E^S_{+|x},\mbb E^S_{-|x},\mbb E^S_{\varnothing|x}
\right\}
=
\left\{
\frac14\op{\phi_x}{\phi_x}^{S},
\frac14\op{\phi_x^\perp}{\phi_x^\perp}^{S},
\frac34\mathbb I^S
\right\}.
\label{eq:two-ancilla-POVM}
\end{equation}
The sum of the conclusive POVM elements is $\mbb I^S/4$, so conditioning on a conclusive outcome implements the desired projective measurement with state- and setting-independent success probability $1/4$.
Applied independently to two entangled qubits, these measurements reproduce the corresponding projective-measurement correlations upon retaining jointly conclusive events, whose ideal probability is $1/16$. A maximally entangled state and suitable settings therefore yield the CHSH value $2\sqrt2$. Interpreting this postselected violation as a Bell test requires a fair-sampling assumption~\cite{Orsucci2020}; the detection loophole remains open. Ancilla-preparation errors and mode mismatch can modify the effective POVM and must be accounted for experimentally.

\section{Ancilla-assisted measurements over dynamic free-space channels}
\label{sec:turbulence}
Dynamic free-space channels pose several challenges for frequency-bin measurements, including maintaining a stable phase reference between spatially separated nodes, preserving the spatial-mode properties required by the measurement apparatus, and fluctuations in received intensity due to atmospheric turbulence. Typical frequency-bin measurement schemes based on electro-optic modulation and large interferometers rely on single-spatial-mode operation thus necessitating adaptive optics or significant modal filtering for implementations over turbulent free-space channels \cite{Vinet2025,vinet_time-resolved_2026}. In contrast, the single-photon-ancilla protocol in Sec.~\ref{sec:ancilla_experiment} relies on two-photon interference between the signal and the selected ancilla at a balanced beam splitter. Its relevant requirement is therefore not preservation of a prescribed spatial mode, but indistinguishability of the signal and selected ancilla at the interference stage. In this section, we show that, for a time-multiplexed ancilla bank, this condition is naturally satisfied when the temporal extent of the bank is short compared with the atmospheric coherence time.
\begin{figure}
    \centering
    \includegraphics[width=\linewidth]{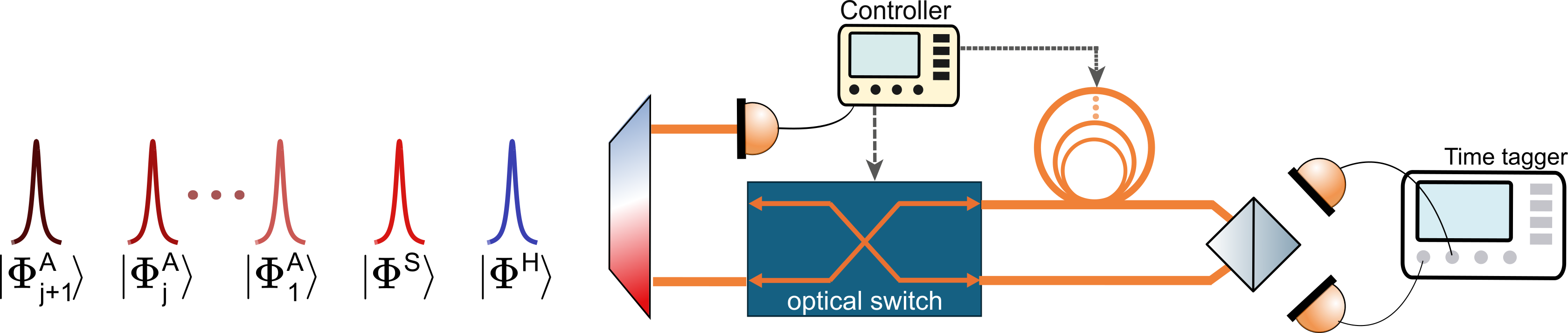}
    \caption{Linear-optical implementation of the time multiplexed ancilla bank measurement. An out-of-band classical header $\ket{\Phi^H}$ precedes the signal $\ket{\Phi^S}$ and time-multiplexed ancilla bank and is spectrally demultiplexed and detected at the receiver, providing a local timing reference. The controller configures the optical
    switch and programmable delay line to temporally overlap the signal with the selected ancilla $\ket{\Phi^A_i}$ at a balanced beam splitter, thereby implementing the desired ancilla-assisted measurement.}
    \label{fig:ancilla_bank}
\end{figure}
\par We consider the time-multiplexed implementation illustrated in
Fig.~\ref{fig:ancilla_bank}. Each transmitted packet consists of an
out-of-band classical header followed by the signal photon and a bank of ancilla photons $\{|\phi_j\rangle\}_{j=1}^{N_A}$ occupying distinct time bins. At the receiver, the leading header is spectrally demultiplexed from the quantum channel and detected on a dedicated detector, establishing a packet-local timing reference. Detection of the header triggers the receiver controller, which configures an optical switch and programmable delay line according to the selected measurement setting. The signal is then delayed such that it temporally overlaps with the corresponding ancilla $|\phi_i\rangle$ at the balanced beam splitter, while the remaining ancillas are discarded. 

Because the timing reference is transmitted with each packet, this
architecture does not require synchronization to an independently
generated receiver-side ancilla. Moreover, the signal and ancilla bank co-propagate through the same free-space channel, such that closely spaced photons experience strongly correlated turbulence-induced spatial transformations. Alternatively, active selection may be replaced by a passive delay network in which the different signal--ancilla pairings are identified from their detection times and the desired projection is post-selected, at the cost of a reduced success probability.

As established in Eq.~\ref{eq:single_ancilla_probability}, the coincidence probability depends on the overlap between the signal and ancilla states. For the time-multiplexed implementation, assuming that
the relevant optical degrees of freedom are separable, we model the dominant contributions to their indistinguishability as
\begin{equation}
P_{\mathrm{coin}}=
\frac{1}{2}
\left[
1-
\mc M_0
\mc M_{\mathrm{sp}}(\Delta T)
\mc M_{\mathrm{tf}}(\delta\tau)
\right],
\label{eq:HOM_combined}
\end{equation}

where $\Delta T=T_{A_i}-T_S$ is the temporal separation between the selected ancilla and the signal, $\delta\tau$ is their residual timing mismatch after receiver-side recombination, and $\mc M_0$ accounts for other imperfections such as polarization or source mismatch. The two timescales have distinct physical roles: $\Delta T$ determines how much the free-space channel evolves between transmission of the signal and ancilla, whereas $\delta\tau$ determines their temporal--frequency indistinguishability at the beam splitter.
\subsection{Spatial-mode indistinguishability}
\begin{figure*}[t]
    \centering

    \begin{subfigure}[t]{0.48\textwidth}
        \centering
        \includegraphics[width=\linewidth]{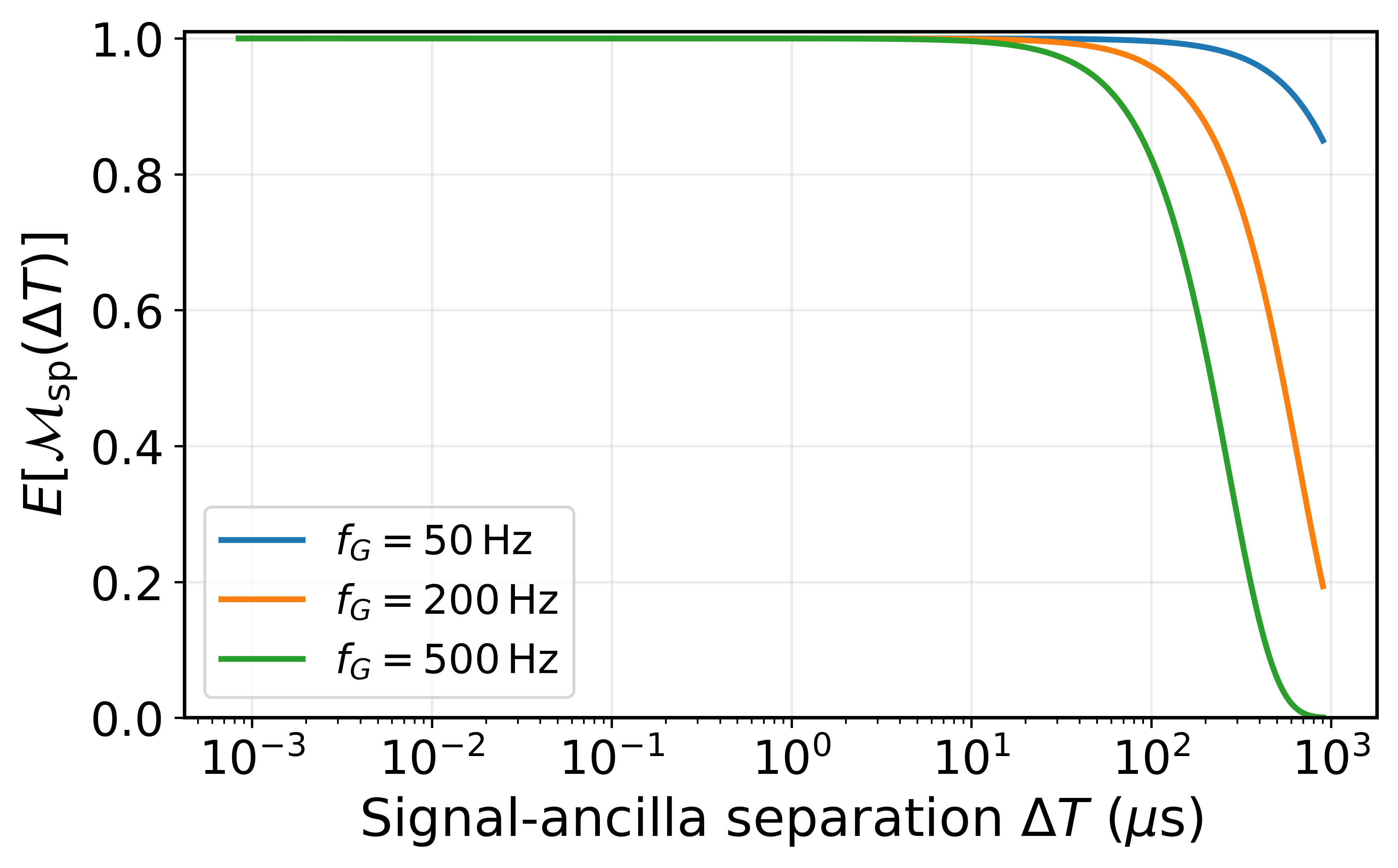}
        \caption{}
        \label{fig:turbulence_spatial}
    \end{subfigure}
    \hfill
    \begin{subfigure}[t]{0.48\textwidth}
        \centering
        \includegraphics[width=\linewidth]{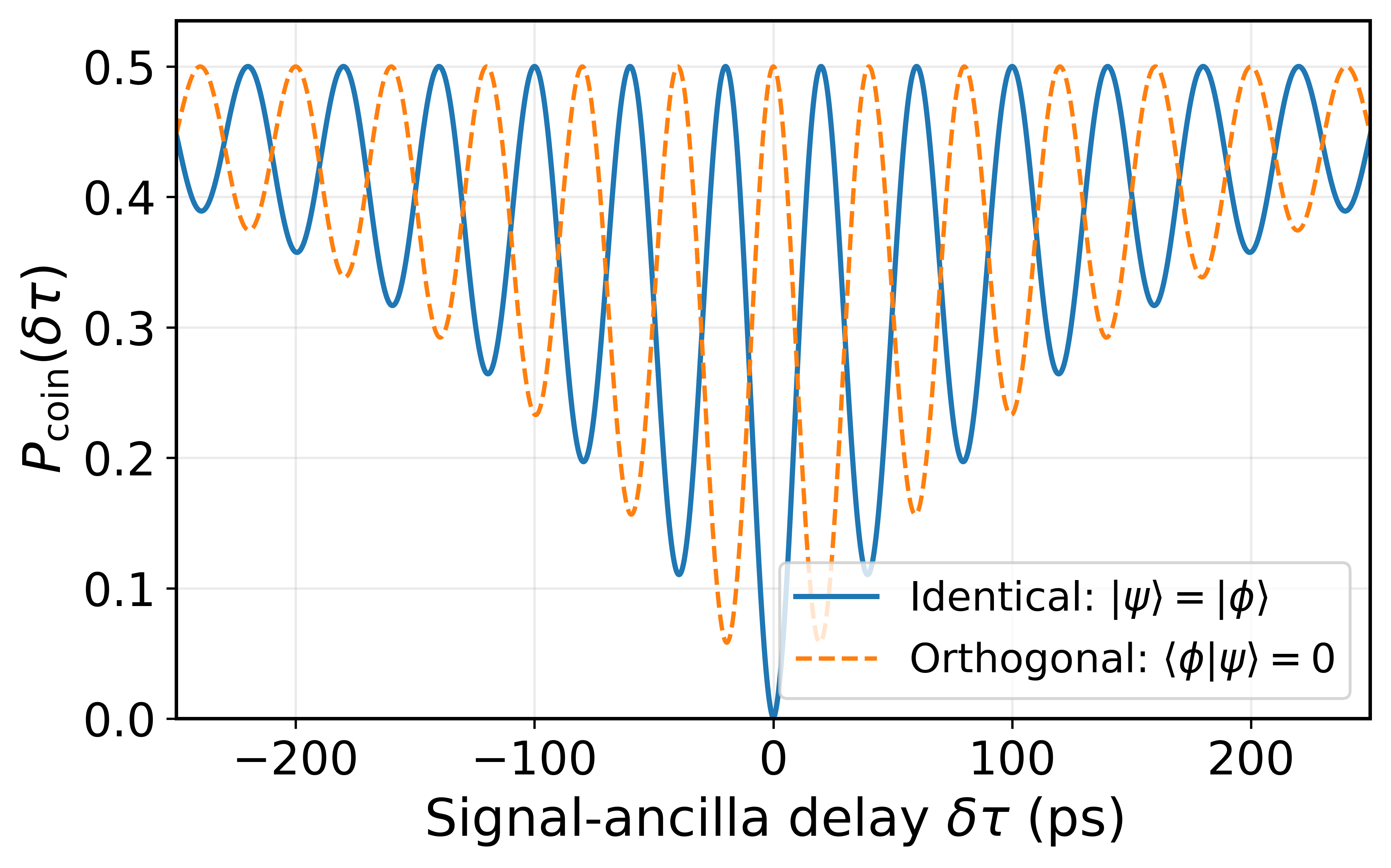}
        \caption{}
        \label{fig:hom_ancilla}
    \end{subfigure}

    \caption{
    Spatial and temporal--frequency indistinguishability
    in ancilla-assisted interference.
    (a) Turbulence-induced reduction in spatial indistinguishability evaluated using Eq.~\eqref{eq:Msp_temporal} for representative Greenwood frequencies $f_G=50$, $200$, and $500~\mathrm{Hz}$, assuming $c_{\mathrm{turb}}=1$.
    (b) HOM coincidence probability as a function of
    residual signal--ancilla delay $\delta\tau$ for
    identical and orthogonal, equally weighted frequency-bin
    states. The oscillation period is determined by the
    frequency-bin separation, while the linewidth
    determines the decay envelope. Here, we assume the frequency-bin separation is $\Delta f=25~\mathrm{GHz}$ and the Lorentzian photon
    linewidth is $\Delta \nu=1~\mathrm{GHz}$.
    }
    \label{fig:turbulence}
\end{figure*}

We explicitly include the transverse spatial degree of freedom, described by the Hilbert space $\mc H_{\mathrm{sp}}$. Let
$\ket{u}\in\mc H_{\mathrm{sp}}$ denote the spatial mode at the channel input and let $\mc U(t)$ denote the turbulence-induced transformation acting on this degree of freedom for a photon transmitted at time $t$. The spatial states of the signal and an ancilla transmitted at times $t$ and $t+\Delta T$, respectively, are
\begin{align}
\rho_S^{\mathrm{sp}}(t)=\mc U(t)\ket{u}\bra{u}\mc U^\dagger(t),\quad
\rho_A^{\mathrm{sp}}(t+\Delta T)=\mc U(t+\Delta T)\ket{u}\bra{u}\mc U^\dagger(t+\Delta T).
\end{align}
Their spatial contribution to the two-photon indistinguishability is
therefore
\begin{equation}
\mc M_{\mathrm{sp}}(t,\Delta T)
=
\left|
\bra{u}
\mc U^\dagger(t)\mc U(t+\Delta T)
\ket{u}
\right|^2.
\label{eq:Msp_definition}
\end{equation}
The spatial indistinguishability is governed by the temporal evolution of the channel between the two transmissions. To quantify this decorrelation, we consider a phase-dominated paraxial model,
\begin{equation}
\psi(\bm r,t)
=
u(\bm r)e^{i\phi(\bm r,t)},
\end{equation}
where $u(\bm r)$ is the transverse field envelope at the channel input
and $\phi(\bm r,t)$ is the turbulence-induced transverse phase.
The corresponding spatial indistinguishability is
\begin{equation}
\mc M_{\mathrm{sp}}(t,\Delta T)
=
\left|
\int d^2\bm r\,
|u(\bm r)|^2
e^{i[\phi(\bm r,t+\Delta T)-\phi(\bm r,t)]}
\right|^2.
\label{eq:Msp_phase}
\end{equation}
The experimentally relevant quantity is the spatial overlap averaged over
turbulence realizations. For Gaussian phase statistics,
\begin{align}
E\left[\mc M_{\mathrm{sp}}(t,\Delta T)\right]&=\int d^2\bm r\,d^2\bm r'|u(\bm r)|^2|u(\bm r')|^2\times\exp\left[-\frac{1}{2}D_{\delta\phi}(\bm r-\bm r';\Delta T)\right],
\label{eq:Msp_structure}
\end{align}
where
$\delta\phi_{\Delta T}(\bm r)
=\phi(\bm r,t+\Delta T)-\phi(\bm r,t)$ and $D_{\delta\phi}$ is the corresponding phase structure function.
For Kolmogorov turbulence, the spatial phase structure function follows $D_\phi(\rho)\propto(\rho/r_0)^{5/3}$, where $\rho=|\bm r-\bm r'|$ is the transverse separation and $r_0$ is the Fried coherence length \cite{Fried:66}. Under the frozen-flow approximation, temporal evolution corresponds to an effective transverse displacement $v_{\mathrm{eff}}\Delta T$. We therefore adopt the phenomenological model
\begin{equation}
E\left[\mc M_{\mathrm{sp}}(\Delta T)\right]
\simeq
\exp\left[
-c_{\mathrm{turb}}
\left(
\frac{\Delta T}{\tau_0}
\right)^{5/3}
\right],
\label{eq:Msp_temporal}
\end{equation}
where $\tau_0$ is the atmospheric coherence time and
$c_{\mathrm{turb}}$ is an order-unity coefficient that depends on the
normalization of $\tau_0$ and the spatial-mode geometry. The atmospheric coherence time is related to the Greenwood frequency $f_G$, which characterizes the temporal bandwidth of atmospheric turbulence, through $\tau_0 f_G\simeq0.134$~\cite{Fried:90}. Figure~\ref{fig:turbulence_spatial} illustrates the turbulence-induced reduction in spatial indistinguishability for Greenwood frequencies spanning representative slow to fast atmospheric dynamics in satellite-to-ground optical links \cite{10.1117/1.OE.56.12.126111,PhysRevApplied.16.014067}. Provided the temporal extent of the ancilla bank is short compared with $\tau_0$, the signal and candidate ancillas experience nearly the same turbulence-induced spatial transformation and remain highly indistinguishable at the interference stage.

The size of the time-multiplexed ancilla bank ($N_A$) is therefore constrained by two requirements. First, the signal and the ancillas must initially occupy distinguishable temporal modes. $\Delta T_{\mathrm{min}}$ is therefore set by requiring the overlap between adjacent temporal modes to remain below a chosen threshold $\epsilon$. Second, the total temporal extent of the signal and ancilla bank must remain sufficiently short that all photons experience approximately the same atmospheric transformation, as illustrated in Fig.~\ref{fig:turbulence_spatial}. For $N_A$ equally spaced ancillas immediately following the signal, this requires $N_A\Delta T\ll\tau_0$.
As a representative example, photons generated from a microring resonator with a Lorentzian linewidth $\Delta \nu=1~\mathrm{GHz}$ have a characteristic temporal coherence scale of $1/(\pi\Delta \nu)\simeq 320~\mathrm{ps}$. An ancilla spacing on the order of $\Delta T=1~\mathrm{ns}$ provides well-separated temporal modes with an adjacent-mode overlap below $0.2\%$. For moderate turbulence with a Greenwood frequency $f_G=200~\mathrm{Hz}$, corresponding to an atmospheric coherence time $\tau_0\simeq0.67~\mathrm{ms}$, the photonic and atmospheric timescales differ by more than five orders of magnitude. Consequently, ancilla banks containing thousands to tens of thousands of temporal modes can readily satisfy $N_A\Delta T\ll\tau_0$.

\subsection{Temporal--frequency indistinguishability}
The receiver implementation may introduce a residual timing mismatch $\delta\tau$ between the signal and the selected ancilla at the beam splitter. This mismatch can arise from the finite precision of the programmable delay line, including when compensating for changes in propagation time due to
satellite motion~\cite{Vinet2025}, as well as jitter associated with the control electronics.
These imperfections affect both the temporal-envelope overlap and the relative phases between frequency bins.
We assume that each frequency bin has the same normalized spectral envelope $g(\Omega)$, where $\Omega$ denotes the detuning from the bin center. The signal and ancilla states may then be written as
\begin{equation}
    \ket{\psi} = \sum_k a_k \int d\Omega\,
    g(\Omega)\ket{\omega_k+\Omega},
    \label{eq:signal_spectral}
\end{equation}
and
\begin{equation}
    \ket{\phi} = \sum_k c_k \int d\Omega\,
    g(\Omega)\ket{\omega_k+\Omega},
    \label{eq:ancilla_spectral}
\end{equation}
where $\omega_k$ is the center frequency of bin $k$,
and $a_k$ and $c_k$ are the corresponding frequency-bin
amplitudes of the signal and ancilla, respectively.

If spectral overlap between distinct bins is negligible, a residual delay $\delta\tau$ then gives the
temporal--frequency indistinguishability
\begin{equation}
\mc M_{\mathrm{tf}}(\delta\tau)
=
|G(\delta\tau)|^2
\left|
\sum_k a_k^*c_k e^{-i\omega_k\delta\tau}
\right|^2,
\label{eq:Mtf}
\end{equation}
where
\begin{equation}
G(\delta\tau)
=
\int d\Omega\,|g(\Omega)|^2e^{-i\Omega\delta\tau}
\end{equation}
is the temporal-envelope overlap.
To illustrate the resulting interference, consider
equally weighted two-bin signal and ancilla states
with angular-frequency separation
$\delta\omega=\omega_2-\omega_1
=2\pi\times25~\mathrm{GHz}$.
For identical states,
$\ket{\psi}=\ket{\phi}
=(\ket{\omega_1}+\ket{\omega_2})/\sqrt{2}$,
and a Lorentzian spectral intensity with full width at half maximum $\Delta \nu=1~\mathrm{GHz}$,
the coincidence probability becomes
\begin{equation}
P_{\mathrm{coin}}(\delta\tau)
=
\frac{1}{2}
\left[
1-e^{-2\pi\Delta \nu|\delta\tau|}
\cos^2\left(\frac{\delta\omega\,\delta\tau}{2}\right)
\right],
\label{eq:hom_temporal}
\end{equation}
assuming ideal spatial and unencoded mode matching.
As shown in Fig.~\ref{fig:hom_ancilla}, the coincidence
probability exhibits a Hong--Ou--Mandel (HOM) dip at
zero relative delay, accompanied by oscillations
determined by the frequency-bin separation, analogous to the
frequency-dependent HOM interference reported by
Ramelow \textit{et al.}~\cite{Ramelow2009}.
The finite photon linewidth sets the decay envelope
of these oscillations. For orthogonal two-bin states,
the coincidence probability instead reaches $1/2$
at zero delay, consistent with Eq.~\ref{eq:single_ancilla_probability}.

\subsection{Channel loss and scintillation}
In addition to mode distortions, atmospheric turbulence produces fluctuations in the received intensity through scintillation, which can be modeled as time-dependent loss. For the single-photon ancilla of Protocol~1, frequency-independent loss does not modify the normalized
frequency state of either photon. Conditioned on both the signal and ancilla reaching the beam splitter, the effective POVM in Eq.~\ref{eq:proto1} is therefore unchanged. Loss and scintillation instead modify the probability of a
successful measurement.
For co-propagating signal and ancilla photons separated by $\Delta T$, let $\bar{\eta}_S$ and
$\bar{\eta}_A$ denote their respective mean channel transmissions. The corresponding rate factor is
\begin{equation}
\left\langle\eta_S(t)\eta_A(t+\Delta T)\right\rangle =
\bar{\eta}_S\bar{\eta}_A
\left[1+\rho_I(\Delta T)\sigma_I^2\right],
\end{equation}
where $\sigma_I^2$ is the scintillation index, assumed
to be the same for the signal and ancilla, and $\rho_I(\Delta T)$ is the normalized temporal autocorrelation of the intensity fluctuations.
\par 
On the other hand, for a coherent-state ancilla with
mean photon number $\mu_0$ at the transmitter, the
received mean photon number $\mu_{\mathrm{rx}}=\eta_A\mu_0$
fluctuates with the channel transmission. For the number-resolving measurement of Protocol~2, this dependence enters only as an overall prefactor, such that the POVM element associated to the $(1,1)$ outcome remains proportional to the same complementary projector as in Eq.~\ref{eq:proto2}. In contrast, threshold detectors in Protocol~3 cannot distinguish between coincidence events originating from different ancilla photon-number components. Fluctuations in the received ancilla intensity can therefore modify the relative contributions of these components to the measurement. In the weak-ancilla regime, the higher-photon-number corrections enter at second order in $\mu_{\mathrm{rx}}$. When averaging over the ancilla intensity fluctuations alone, these corrections scale with $\langle\mu_{\mathrm{rx}}^2\rangle =
\langle\mu_{\mathrm{rx}}\rangle^2(1+\sigma_I^2)$. 

\section{Ancilla state preparation}
\label{subsec:ancilla_prep}

A practical caveat in the ancilla-assisted schemes of Sec.~\ref{sec:ancilla_experiment} is the preparation of the ancilla spectral mode
\(\ket{\phi}^{A}=\sum_{k=1}^{n}\phi^{k}\ket{\omega_k}^{A}\).
Importantly, our protocols do \emph{not} require implementing an arbitrary unitary on the $n$-bin frequency space, which would be necessary to realize arbitrary projective measurements on the signal states using the EOM-based scheme of Ref.~\cite{Lu2020}.
Rather, we only require the ability to synthesize a \emph{target ancilla state} \(\ket{\phi}^{A}\), which is substantially easier in practice.

One convenient approach uses the same electro-optic building blocks employed in quantum frequency processors~\cite{Lukens2017,congia_fully_2026}. Starting from a narrowband coherent or single-photon optical field, an electro-optic phase modulator (EOM) driven at the frequency-bin spacing \(\Omega=\delta\omega\) generates a coherent set of frequency sidebands. The EOM applies a time-periodic phase \(e^{i\beta\cos(\Omega t+\varphi)}\), which populates sidebands at \(\omega_0+m\Omega\) with amplitudes proportional to Bessel coefficients \(J_m(\beta)\). After restricting to a finite set of $n$ bins using spectral filtering, the resulting state has the form
\begin{equation}
\ket{\psi_{\mathrm{comb}}}^{A}\propto \sum_{k=1}^{n} c_k \ket{\omega_k}^{A},
\end{equation}
for known complex coefficients $c_k$ determined by the modulation depth and RF phase.

A programmable pulse shaper subsequently applies an independently controlled complex weight to each frequency bin,
\begin{equation}
\ket{\psi_{\mathrm{comb}}}^{A}\ \longmapsto\
\ket{\phi}^{A}\propto \sum_{k=1}^{n} s_kc_k\ket{\omega_k}^{A},
\label{eq:shaper_action}
\end{equation}
where \(s_k\in\mathbb C\) specifies the amplitude and phase applied to the \(k\)-th bin. By choosing \(s_k\propto \phi^k/c_k\) (up to an overall attenuation/normalization), one can prepare the desired ancilla mode \(\ket{\phi}^{A}\), provided the comb has non-negligible support on the bins of interest (i.e., \(c_k\neq 0\) for all relevant \(k\)). This method naturally extends to preparing coherent-state ancillas \(\ket{\alpha_\phi}^{A}\) by applying the same spectral mask to a classical coherent field.

\par We emphasize that the above procedure addresses \emph{state synthesis} rather than \emph{universal control}. Implementing arbitrary projective measurements on an \(n\)-bin system generally requires realizing arbitrary unitary transformations on \(\mc H_n\). In the frequency domain, such transformations are commonly implemented by cascading multiple EOMs interleaved with pulse shapers. By contrast, preparing a target ancilla state \(\ket{\phi}^{A}\) can often be achieved using a single EOM to generate a coherent frequency comb followed by a single pulse shaper to set the desired complex weights. Ancilla state preparation can therefore be considerably less experimentally demanding than implementing universal control over the frequency-bin space.
\blk
\section{Conclusion}

We have developed an ancilla-assisted framework for dephasing-free frequency measurements, using an optical reference that shares the signal’s phase evolution. The protocols use linear optics and time- and frequency-non-resolving detectors. We derived the effective measurements for single-photon and coherent-state ancillas and connected them to tomography, state-overlap estimation, and entanglement and Schmidt-number certification.

The framework allows measurement settings to be controlled through ancilla preparation. For free-space implementations, co-transmitted ancillas can reduce sensitivity to spatial-mode distortions when the signal and ancilla experience sufficiently correlated channel transformations. Practical performance depends on photon loss, mode matching, and relative-delay stability. Experimental tests under controlled phase drift and spatial-mode distortions would provide a useful next step towards implementing the proposed protocols.

\section*{Declarations}
\subsection*{Funding}
The authors acknowledge support from the Natural Sciences and Engineering Research Council of Canada (NSERC) Alliance program and the Canada Excellence Research Chair program (CERC). S.V. thanks NSERC CGS-D for personal funding. 
\subsection*{Competing interests} 
The authors declare no conflicts of interest.
\subsection*{Code availability}
The simulation code used in this manuscript may be obtained from the authors upon reasonable request.
\subsection*{Authors' contributions} 
Y.Z. conceived the original idea. Y.Z. and S.V. developed the framework and carried out the analysis. S.V. and Y.Z. wrote and revised the manuscript. T.J. supervised the work. All authors commented on the manuscript.
\subsection*{Acknowledgments} 
The authors thank Wilson Wu and Luke Neal for useful discussions.

\begin{appendices}
\section{Proof of Protocol~\ref{result:one-ancilla-n}}
\label{app:pullback}

In this appendix, we give the intermediate steps showing that, for a $50{:}50$ beam splitter and frequency-non-resolving coincidence detection at the output ports $C,D$, the pulled-back projector on the input ports $S,A$ reduces—after restricting to the single-photon-per-input subspace—to the antisymmetric projector in Eq.~\eqref{eq:pullback_BS}.

We recall that the coincidence event at the outputs is represented by
\begin{align}
\mathbb{P}^{CD}
&:=\sum_{j,k=1}^{n}\op{\omega_j}{\omega_j}^{C}\otimes \op{\omega_k}{\omega_k}^{D},
\label{eq:app_PCD}
\end{align}
where $\ket{\omega_j}^{C}:=\hat a_{C,j}^\dagger\ket{0}$ and $\ket{\omega_k}^{D}:=\hat a_{D,k}^\dagger\ket{0}.$

In Protocol~\ref{result:one-ancilla-n}, the unitary $U$ is the $50{:}50$ beam splitter $U_{\mathrm{BS}}$, so the pullback projector on the input ports is
\begin{equation}
\mathbb{P}^{SA}=U_{\mathrm{BS}}^\dagger  \mathbb{P}^{CD}  U_{\mathrm{BS}}.
\label{eq:app_pullback}
\end{equation}
Since $U_{\mathrm{BS}}$ is passive (photon-number conserving), it leaves the vacuum invariant, $U_{\mathrm{BS}}\ket{0}=\ket{0}$, and conjugation is multiplicative,
$U^\dagger XYU=(U^\dagger XU)(U^\dagger YU)$.

To evaluate Eq.~\eqref{eq:app_pullback}, we use the inverse beam-splitter relations for the output creation operators for $k=1,\dots,n$: 
\begin{equation}
U^{\dagger}_{\rm BS}\hat a_{C,k}^\dagger U_{\rm BS}=\frac{\hat a_{S,k}^\dagger+\hat a_{A,k}^\dagger}{\sqrt2},
\qquad
U_{\rm BS}^{\dagger}\hat a_{D,k}^\dagger U_{\rm BS}=\frac{\hat a_{S,k}^\dagger-\hat a_{A,k}^\dagger}{\sqrt2}.
\label{eq:app_BSinv}
\end{equation}
Substituting Eq.~\eqref{eq:app_BSinv} yields
\begin{align}
U_{\rm BS}^{\dagger}\hat a_{C,j}^\dagger \hat a_{D,k}^\dagger\ket{0}=\frac12\Bigl(
\hat a_{S,j}^\dagger \hat a_{S,k}^\dagger
-\hat a_{S,j}^\dagger \hat a_{A,k}^\dagger
+\hat a_{A,j}^\dagger \hat a_{S,k}^\dagger
-\hat a_{A,j}^\dagger \hat a_{A,k}^\dagger
\Bigr)\ket{0}.\label{eq:app_expand}
\end{align}

We now restrict to the single-photon-per-input subspace (one photon in port $S$ and one photon in port $A$). Equivalently, we discard the components with two photons in the same input port, i.e., the $\hat a_{S}^\dagger \hat a_{S}^\dagger$ and $\hat a_{A}^\dagger \hat a_{A}^\dagger$ terms in Eq.~\eqref{eq:app_expand}. On this subspace,
\begin{align}
U_{\rm BS}\hat a_{C,j}^\dagger \hat a_{D,k}^\dagger\ket{0}\mapsto\frac12\Bigl(-\hat a_{S,j}^\dagger \hat a_{A,k}^\dagger+\hat a_{S,k}^\dagger \hat a_{A,j}^\dagger\Bigr)\ket{0}.
\label{eq:app_restrict}
\end{align}
For $j\neq k$, the right-hand side is proportional to the antisymmetric state
\begin{align}
\ket{\Psi^-_{jk}}^{SA}:=\frac{1}{\sqrt2}\Bigl(\ket{\omega_j}^{S}\ket{\omega_k}^{A}-\ket{\omega_k}^{S}\ket{\omega_j}^{A}\Bigr)=\frac{1}{\sqrt2}\Bigl(
\hat a_{S,j}^\dagger \hat a_{A,k}^\dagger
-\hat a_{S,k}^\dagger \hat a_{A,j}^\dagger
\Bigr)\ket{0}.
\label{eq:app_psiminus}
\end{align}
Substituting Eqs.~\eqref{eq:app_restrict}--\eqref{eq:app_psiminus} into Eq.~\eqref{eq:app_PCD} and using Eq.~\eqref{eq:app_pullback}, we find that, on the single-photon-per-input subspace,
\begin{equation}
\mathbb{P}^{SA}=U_{\mathrm{BS}}^\dagger  \mathbb{P}^{CD}  U_{\mathrm{BS}}=\sum_{j<k}\op{\Psi^-_{jk}}{\Psi^-_{jk}}^{SA},
\label{eq:app_result}
\end{equation}
which is Eq.~\eqref{eq:pullback_BS} in the main text.

Finally, note that each $\ket{\Psi^-_{jk}}^{SA}$ is supported on a fixed total frequency $\omega_j+\omega_k$; hence the antisymmetric projector is invariant under the global dephasing map introduced in Sec.~\ref{subsec:joint_dephasing}, i.e.,
$\Delta_{\mathrm{glob}}(\mathbb{P}^{SA})=\mathbb{P}^{SA}$.

\section{Proof of Protocols~\ref{result:coh-NR} and~\ref{result:coh-click}}
\label{app:Pi_rs}

In this appendix, we derive the closed form of the number-resolved POVM elements
$\mbb{E}^S_{r,s}(\phi,\mu)$ in Eq.~\ref{eq:Pi_rs_closed}. The signal port $S$ contains a single photon in
$\mathcal H_n^{S}=\mathrm{span}\{\ket{\omega_k}^{S}\}_{k=1}^n$, and the ancilla port $A$ is prepared in a coherent state $\ket{\alpha_{\phi}}$
with spectral-mode creation operator $\hat a^{\dagger}_{A,\phi}=\sum_{k=1}^n\phi^k\hat a^{\dagger}_{A,k}$.

The induced POVM element on the single-photon signal space is then 
\begin{align} 
&\mbb{E}^S_{r,s}(\phi,\mu) =\tr_A \left[ (\mathbb I^{S}\otimes\op{\alpha_\phi}{\alpha_\phi}^{A})  U_{\mathrm{BS}}^\dagger \mathbb{P}^{CD}_{r,s} U_{\mathrm{BS}} \right] \label{eq:Pi_rs_def}\\ &=\sum_{m=0}^{\infty} P_m  \tr_A \left[ (\mathbb I^{S}\otimes\op{m_\phi}{m_\phi}^{A})  U_{\mathrm{BS}}^\dagger \mathbb{P}^{CD}_{r,s} U_{\mathrm{BS}} \right]. 
\notag \end{align}
where $P_{m}$ is the Poisson probability of having $m$ photons in the ancilla mode.
\subsection{Symmetry reduction}
Fix $m$ and $(r,s)$ with $r+s=m+1$. Since the ancilla occupies only the mode $\ket{\phi}$ and the output measurement is
frequency-non-resolving, the construction is invariant under any unitary acting on the subspace orthogonal to $\ket{\phi}$.
Equivalently, $\mbb{E}^S_{r,s}(\phi,\mu)$ commutes with all unitaries of the form $V=\op{\phi}{\phi}+V_\perp$ on $\mathcal H_n^{S}$. Denote 
\begin{align}
\mbb{E}^S_{r,s}(\phi,\mu)=P_{r+s-1}\tilde{\mbb{E}}^S_{r,s}(\phi,\mu),
\end{align}
By Schur's lemma,
\begin{equation}
\tilde{\mbb{E}}^S_{r,s}(\phi,\mu)
=
p_\perp(r,s) \mathbb I^{S}
+\bigl(p_\parallel(r,s)-p_\perp(r,s)\bigr)\op{\phi}{\phi}^{S},
\label{eq:Pi_form}
\end{equation}
where $p_\perp(r,s)$ is the probability of outcome $(r,s)$ for any signal state orthogonal to $\ket{\phi}$, and $p_\parallel(r,s)$
is the probability if the signal state is precisely $\ket{\phi}$.

\subsection{Computing $p_\perp$ and $p_\parallel$}
\paragraph{Case 1: signal orthogonal to $\ket{\phi}$.}
Let the signal be in a mode $\ket{\psi}$ with $\bra{\phi}{\psi}\rangle=0$. Then only the signal photon in mode $\psi$ is split
$C/D$ with probabilities $1/2$, while the $m$ ancilla photons in mode $\phi$ split binomially. For $r+s=m+1$ this gives
\begin{equation}
p_\perp(r,s)
=\frac{1}{2}\frac{\binom{m}{s}}{2^{m}}+\frac{1}{2}\frac{\binom{m}{s-1}}{2^{m}}
=\frac{\binom{m+1}{s}}{2^{m+1}}.
\label{eq:pperp}
\end{equation}

\paragraph{Case 2: signal in mode $\ket{\phi}$.}
Now the relevant input state is
\begin{equation}
\ket{\mathrm{in}}=\frac{\hat a_{S,\phi}^\dagger(\hat a_{A,\phi}^\dagger)^m}{\sqrt{m!}}\ket{0}.
\end{equation}
Using the beam splitter transformation in Eq~\ref{eq:BS_forward}, the probability of the term with $s$ photons in $D$ and $r=m+1-s$ photons in $C$ is given as:
\begin{equation}
p_\parallel(r,s)
=\frac{1}{2^{m+1}}\frac{r! s!}{m!}\Bigl[\binom{m}{s}-\binom{m}{s-1}\Bigr]^2
=\frac{(r-s)^2}{r+s}\frac{\binom{r+s}{s}}{2^{r+s}},
\label{eq:ppar}
\end{equation}
where in the last step we used $m=r+s-1$.

\subsection{Final expression}
Substituting Eqs.~\eqref{eq:pperp}--\eqref{eq:ppar} into Eq.~\eqref{eq:Pi_form} and multiplying by the Poisson weight
$P_{r+s-1}=\frac{e^{-\mu}\mu^{r+s-1}}{(r+s-1)!}$ gives
\begin{align}
\mbb{E}^S_{r,s}(\phi,\mu)=\frac{e^{-\mu}\mu^{r+s-1}}{(r+s-1)!}\frac{\binom{r+s}{s}}{2^{r+s}}\Biggl[\mathbb I^{S}+\left(\frac{(r-s)^2}{r+s}-1\right)\op{\phi}{\phi}^{S}\Biggr],
\end{align}
which is Eq.~\ref{eq:Pi_rs_closed} in the main text. 

\end{appendices}

\end{document}